\documentclass[
preprint,
superscriptaddress,
 amsmath,amssymb,
 aps,
prb,
]{revtex4-2}

\usepackage{graphicx}
\usepackage{dcolumn}
\usepackage{bm}
\usepackage{color}
\usepackage[normalem]{ulem}

\begin{document}

\title{Single-digit nanometer resolution soft X-ray ptychography\\ at a bending magnet beamline}

\author{Simone Finizio}
\email{simone.finizio@psi.ch}
\affiliation{Paul Scherrer Institut, 5232 Villigen PSI, Switzerland}

\author{Ginevra Lautizi}
\affiliation{Department of Materials, ETH Z\"urich, 8093 Z\"urich, Switzerland}

\author{Erik Fr\"ojdh}
\affiliation{Paul Scherrer Institut, 5232 Villigen PSI, Switzerland}

\author{Jiaguo Zhang}
\affiliation{Paul Scherrer Institut, 5232 Villigen PSI, Switzerland}

\author{Swathilakshmi Swathilakshmi}
\affiliation{Paul Scherrer Institut, 5232 Villigen PSI, Switzerland}

\author{Armin Kleibert}
\affiliation{Paul Scherrer Institut, 5232 Villigen PSI, Switzerland}

\author{Christian David}
\affiliation{Paul Scherrer Institut, 5232 Villigen PSI, Switzerland}

\author{Benedikt R\"osner}
\affiliation{Paul Scherrer Institut, 5232 Villigen PSI, Switzerland}

\author{J\"org Raabe}
\affiliation{Paul Scherrer Institut, 5232 Villigen PSI, Switzerland}

\date{\today}

\begin{abstract}
Soft X-ray ptychography is a powerful microscopy technique combining strong contrast mechanisms with high spatial resolution. As ptychography relies on coherent illumination, its implementation has been mostly limited to undulator-based beamlines, featuring a much higher brilliance than other X-ray sources. However, undulator-based beamlines are complex and costly instruments, commonly with rather limited beam availability. In this work, we present how a simple bending magnet-based beamline at a fourth-generation X-ray light source can perform soft X-ray ptychographic imaging with single-digit nanometer resolution under normal user operation conditions. The performances of the bending magnet based instrument were validated on a Siemens star resolution target, on a low-contrast Fe nanoparticle sample, and on a Fe$_3$GaTe$_2$ ferromagnetic sample.
\end{abstract}

\maketitle


Soft X-ray ptychography, a coherent diffractive imaging (CDI) technique, has recently experienced a significant increase in imaging performances also due to the concurrent innovations in two-dimensional (2D) soft X-ray detectors. The last generation of detectors is becoming more and more sensitive to soft X-ray photons \cite{Baruffaldi2025}. In addition, computational power, especially graphical processing unit (GPU) supported parallel computing, is becoming increasingly available. Thanks to these developments, spatial resolutions that were unthinkable a mere decade ago are becoming routinely accessible to experimentalists \cite{Shi2016, Shapiro2020, Butcher2025c}, allowing for the combination of high-resolution imaging with the powerful contrast mechanisms available at soft X-ray energies \cite{Butcher2025c, Butcher2024, Neethirajan2024}.


So far, soft X-ray ptychography has been mostly performed at undulator-based synchrotron beamlines, exploiting the highly brilliant and coherent X-ray flux delivered by such insertion devices. However, undulator beamlines are complex and demanding instruments, highly requested and often severely overbooked. The number of available ptychography endstations at synchrotron lightsources is therefore limited, making it insufficient to meet the demand of the technique from the scientific community. Next to undulator-based beamlines, most synchrotron lightsources still host bending magnet-based beamlines. In such beamlines, the X-rays are generated from the bending magnet arcs connecting two consecutive straight sections of the electron storage ring. These lines are often significantly simpler in design and operation, more economic, as well as more accessible than their insertion device counterparts. However, this comes at the price of a significantly lower coherent photon flux, placing the attempt of pursuing CDI techniques such as soft X-ray ptychography at a bending magnet as a fundamentally niche activity, with demonstrated spatial resolutions above 10 nm \cite{Yu2018, Savikhin2019}. 

Many recently upgraded 4\textsuperscript{th} generation lightsources, including the Swiss Light Source (SLS), upgraded from a three- to a seven-bend achromat lattice \cite{Streun2018}, have led to a significant reduction of the horizontal emittance, thus improving both the brilliance and coherent fraction of the delivered photon beams \cite{Streun2018, Raimondi2023, Tavares2014}. Although hard X-ray insertion-device beamlines profit the most from these improved sources, bending magnet-based beamlines at soft X-ray energies also receive an improvement of coherent flux, reopening the question on if CDI techniques can be pursued in normal conditions at these beamlines. In this sense, soft X-ray ptychography is an excellent technique for the evolution away from the paradigm that CDI techniques imperatively require the highly brilliant flux of an undulator beamline. In this work, we address this important development and provide evidence that single-digit nanometer spatial resolution soft X-ray ptychography in normal conditions is indeed not limited to undulator beamlines anymore. 



\begin{figure*}
    \centering
    \includegraphics[width=\textwidth]{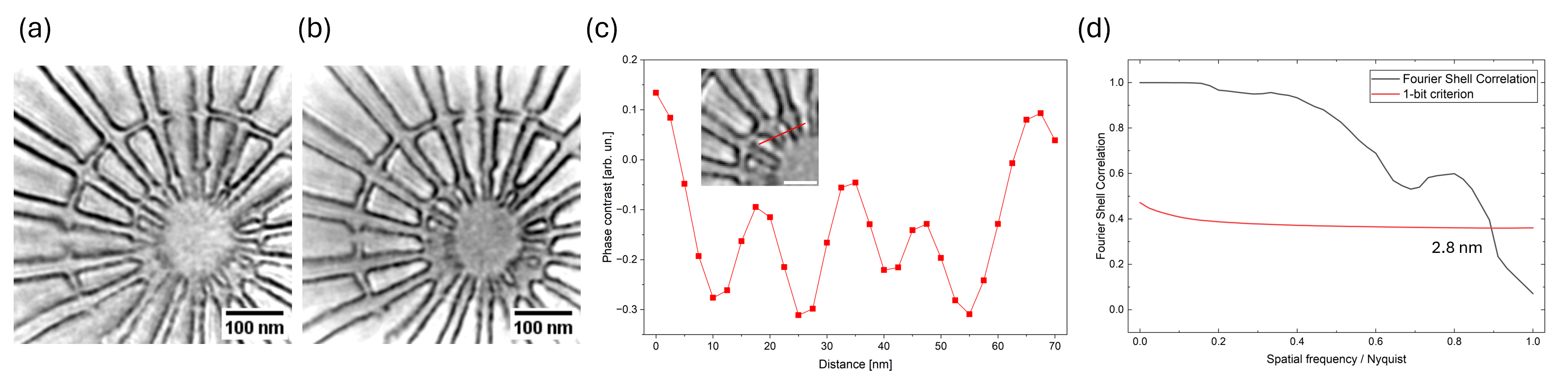}
    \caption{Soft X-ray ptychographic images of a 5 nm Ir Siemens star displayed in (a) amplitude and (b) phase contrast acquired at a photon energy of 700 eV, cropped to a field of view of about 500 nm. One pixel in both images corresponds to 2.5 nm. (c) Line profile across the central spokes of the Siemens star (red line in the phase contrast image shown in the inset - white scalebar corresponds to 50 nm), showing that the 5 nm half-pitch structures are resolved. (d) FSC calculation of the spatial resolution of the image, yielding an effectively pixel-limited 1-bit criterion half-pitch spatial resolution (2.8 nm).}
    \label{fig:Siemens5}
\end{figure*}

We performed soft X-ray ptychographic imaging at the PolLux (X07DA) bending magnet beamline of the SLS. The PolLux beamline has been equipped with a scanning transmission X-ray microscope (STXM) endstation for two decades \cite{pollux_STXM}. At PolLux, a high-precision double-pass heterodyne interferometer is used to determine the position of the sample with respect to the optical axis of the focusing element \cite{Holler2015}. This system is used as part of an active positioning feedback system \cite{Finizio2026} and allows for high-resolution STXM imaging experiments\cite{Roesner2020, Finizio2026}. The high positioning stability capabilities make PolLux the ideal bending magnet-based endstation for demonstrating single-digit nanometer spatial resolutions.

The implementation of the ptychography setup required only one modification to the PolLux endstation: the standard avalanche photodiode point detector utilized to measure the transmitted X-ray beam intensity in STXM mode was replaced by a 2D $512 \times 512$ px$^2$ Eiger-iLGAD (inverse low-gain avalanche photodiode) single-photon counting detector with a square detector pixel size of 75 \textmu m and sensitivity down to about 500 eV \cite{Baruffaldi2025, Butcher2025b}.

The imaging experiments were performed in the defocused probe ptychography scheme \cite{Miao2025}, where a monochromatic and spatially-coherent X-ray beam is focused by a Fresnel zone plate (FZP). The sample is positioned slightly downstream of focal spot, leading to a illumination spot (also known as the \textit{probe}) on the sample surface with a controllable diameter. A ptychographic image is then acquired by scanning the sample in a Fermat spiral pattern \cite{Huang2014} and recording the scattered beam profile in far-field conditions with the 2D X-ray detector. The step size of the scanning is selected such as to guarantee the overlap of the probe between neighboring points of the scan.

A 35 nm outermost zone width FZP with a diameter of 240 \textmu m was utilized to focus the X-ray beam. The FZP has a focal distance of about 4.7 mm at 700 eV. A combined 100 \textmu m diameter center stop and 30 \textmu m diameter pinhole were utilized to guarantee that only the first order focused light reaches the sample. To achieve a spatially coherent illumination of the FZP, a requirement for ptychography, the secondary source slits of the PolLux beamline positioned 1 m upstream of the FZP \cite{pollux_beamline} were set to $8 \times 8$ \textmu m$^2$, delivering a flux of about $2 \times 10^6$ photons/s at the sample in these conditions. The total photon flux delivered by the beamline is comparable to the one delivered by the old third-generation SLS \cite{pollux_STXM} but with an order of magnitude higher coherent fraction \cite{Streun2018}.

A probe diameter of either 400 or 900 nm was utilized for the scanning, and the Fermat spiral pattern was populated with a step of either 25 or 50 nm. Dwell times of 200-1000 ms for each point of the scan were utilized. The exact choice of the imaging parameters depended on the imaged field of view (FOV) and desired image quality. The highest count rate on the detector was of about $5 \times 10^3$ cts/px s, well within the linear regime of the detector \cite{Baruffaldi2025}. 

The images were reconstructed from the recorded diffraction patterns using the PtychoShelves MATLAB package \cite{Wakonig2020} with the combined difference map (1000 iterations) \cite{Thibault2008} and maximum likelihood algorithms (up to 400 iterations) \cite{odstrcil_2018}. No position refinement was performed in the reconstructions. To account for the unavoidable incomplete spatial coherence of the X-ray beam, two to three probe modes were utilized in the reconstructions \cite{thibault_2013}, with the first, coherent, mode containing always about 90\% of the weight, indicating that the probe is predominantly spatially coherent (see supporting information for an example of a probe reconstruction). GPU-assisted computing was employed for the reconstructions. With a NVIDIA A100 40GB GPU, the reconstructions required about 4-5 min to complete. The spatial resolution was determined by calculating the Fourier shell correlation (FSC) with 1-bit criterion \cite{Banterle2013, vanHeel2005} between two consecutive images acquired under same conditions. In the supporting information, the half- and full-pitch spatial resolution calculated both with the 1-bit and 0.5-bit criteria is reported, to allow for an easier comparison with spatial resolution calculations in the literature.


The first experimental verification that bending magnet-based soft X-ray ptychographic imaging is feasible was performed with a standard resolution target sample, i.e., a Siemens star. The Siemens star was fabricated with the line-doubling technique described in detail in \cite{VilaComamala2010, Roesner2020}, using a 5 nm thick Ir layer on a 80 nm thick SiO$_2$ scaffolding (i.e., along the beam axis, a 80 nm thick, 5 nm wide, Ir layer is present at the edges of the SiO$_2$ spokes). The smallest nominal feature of this Siemens star is 5 nm, providing therefore a benchmark sample for the demonstration of a half-pitch spatial resolution of 5 nm.

The Siemens star was imaged with a photon energy of 700 eV (1.77 nm), with a sample-detector distance of 5.3 cm, yielding reconstructed images with a pixel size of 2.5 nm. Figure \ref{fig:Siemens5}(a-b) shows a reconstructed ptychographic image of the 5 nm Siemens star sample displayed in amplitude and phase contrast respectively. The central spokes of the Siemens star are resolved, meaning that the upper limit for the spatial resolution is 5 nm half-pitch. This is confirmed by the plot of the line profile across the spokes of the Siemens star  (Fig. \ref{fig:Siemens5}(c)) and the FSC calculation, yielding an effectively pixel-limited 1-bit half-pitch spatial resolution of 2.8 nm (see Fig. \ref{fig:Siemens5}(d)).

\begin{figure}
    \centering
    \includegraphics[width=0.48\textwidth]{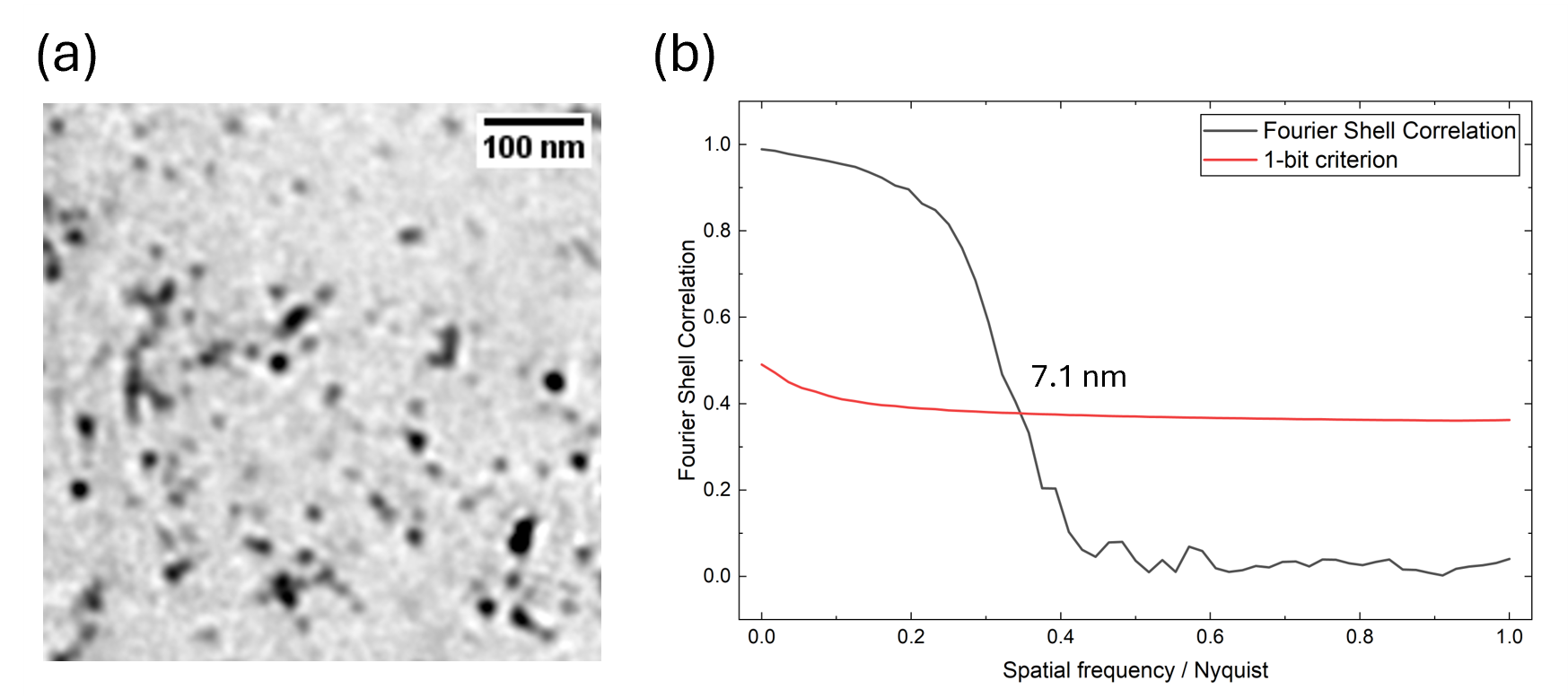}
    \caption{(a) Amplitude contrast soft X-ray ptychographic image acquired at 708 eV of a Fe NP sample. The different diameters of the NPs can be resolved in the image. One pixel in the image corresponds to 2.5 nm. (b) Corresponding FSC calculation of the spatial resolution in the image, yielding a 1-bit criterion half-pitch spatial resolution of 7.1 nm.}
    \label{fig:FeNP}
\end{figure}

While some spokes of the Siemens star are clearly resolved (e.g., the ones utilized for the line profile shown in Fig. \ref{fig:Siemens5}(c)), others shown in Fig. \ref{fig:Siemens5}(a-b) appear to be merged together. This is not originating from a measurement or reconstruction artifact, but rather from the lithographical patterning of the Siemens star (see supporting information for a scanning electron micrograph of a sister device), which resulted in the collapse of some of the smallest spokes \cite{Roesner2020}.

The achieved spatial resolution is at the current state-of-the-art for imaging at 700 eV \cite{Shapiro2020, Butcher2025c}, indicating that a bending magnet beamline can provide imaging performances that were thought to be only achievable at an insertion device. Of course, one cannot ignore that a bending magnet delivers a significantly lower coherent photon flux than an insertion device. The lower flux implies that the acquisition times for equal quality images have to be longer (see the supporting information for a comparison of the imaging times between PolLux and two undulator beamlines). However, while longer acquisition times are required, they are feasible for normal user operation conditions. For example, the $1 \times 1$ \textmu m$^2$ image, from which the cropped region shown in Fig. \ref{fig:Siemens5} originates, required an acquisition time of 10 minutes, yielding an effective pixel dwell time of about 4 ms (pixel size 2.5 nm). This dwell time is comparable to the dwell time required for the acquisition of high-quality STXM images at the PolLux endstation \cite{Finizio2026}. However, as the typical frame dwell times for the images shown here were between 200 and 1000 ms, the demands on the positioning stability are significantly higher than for STXM imaging. PolLux was designed with active stabilization of the sample position in mind \cite{Holler2015}, with a positioning stability better than 4 nm root mean square \cite{Finizio2026}, which proved to be fundamental for the acquisition of the single-digit nanometer spatial resolution images shown here.


Once we demonstrated that single-digit nanometer spatial resolution ptychography is possible in normal user operation conditions at a bending magnet, we verified that the technique is also applicable beyond the simple proof-of-concept of a high-contrast resolution target sample. To demonstrate that single-digit nanometer spatial resolution is achievable in reasonable integration times outside of the proof-of-concept, we investigated a set of agglomerated and isolated Fe nanoparticles (NPs) with a mean diameter of 12 nm deposited on top of an X-ray transparent Si$_3$N$_4$ membrane (details on the growth can be found in \cite{Roesner2020}). The sample was exposed to air between the growth and the ptychography experiments, therefore oxidizing the NPs. The Fe NPs sample combines low-contrast with small features, providing an ideal benchmark case for soft X-ray ptychography.

The Fe NPs were imaged under resonant conditions with the photon energy tuned to the Fe L$_3$ edge (708 eV - 1.75 nm). The same sample-detector distance as for the Siemens star sample was utilized. Figure \ref{fig:FeNP}(a) shows a reconstructed amplitude contrast image of the Fe NP sample. Due to the heterogeneity of the sample, Fe NPs of different diameters can be observed in the image, indicating that the technique can be employed for the investigation of samples combining small features and low contrast. The associated FSC calculation is shown in Fig. \ref{fig:FeNP}(b), where a half-pitch spatial resolution of 7.1 nm was determined.


As mentioned above, one of the main strengths of soft X-ray microscopy is the access to several powerful contrast mechanisms such as the X-ray magnetic circular dichroism (XMCD) effect \cite{Schuetz1987}, allowing one to visualize the domain configuration of magnetic samples at the nanoscale by imaging with a circularly-polarized X-ray beam. Therefore, the final benchmark experiment in this work was to demonstrate dichroic contrast imaging on a magnetic sample. This final sample system was therefore a 160 nm thick flake of the high Curie temperature van-der-Waals ferromagnet Fe$_3$GaTe$_2$ (FGaT) \cite{Lee2023}, stabilizing a perpendicularly-magnetized worm domain state at room temperature and magnetic remanence.

The FGaT was imaged under resonant conditions at the Fe L$_3$ edge (707 eV - 1.75 nm), with an elliptically-polarized X-ray beam featuring an about 50\% circular positive component. The elliptical polarization was achieved by tilting the electron orbit inside the PolLux bending magnet by 180 \textmu rad with respect to the reference orbit \cite{pollux_STXM}. For the FGaT flake, a sample-detector distance of 7.6 cm was selected. A $400 \times 400$ px$^2$ cropped region of the detector was used to obtain faster reconstructions, yielding reconstructed images with a pixel size of 4.5 nm.

\begin{figure}
    \centering
    \includegraphics[width=0.48\textwidth]{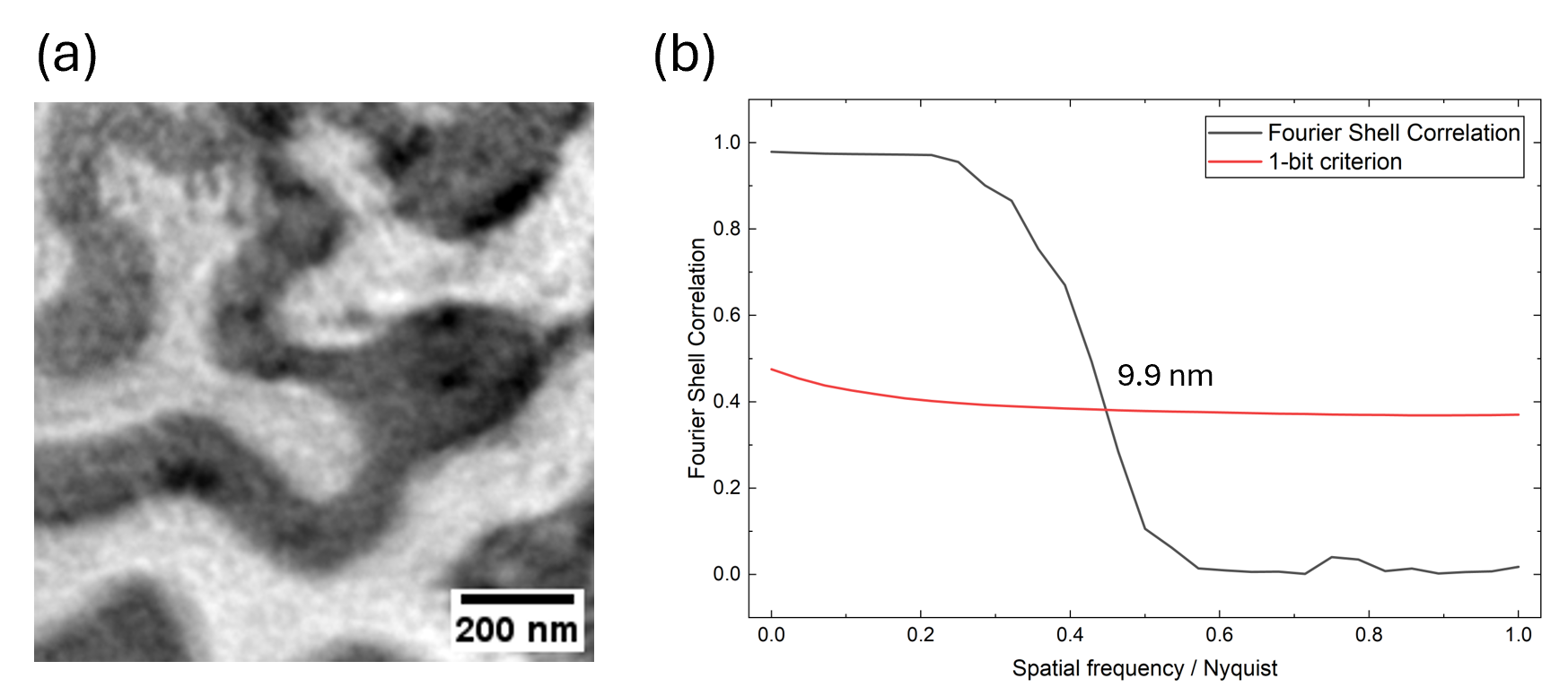}
    \caption{(a) Amplitude contrast soft X-ray ptychographic image at 707 eV of a FGaT sample, showing a clear magnetic contrast. One pixel in the image corresponds to about 4.5 nm. (b) Corresponding FSC calculation of the spatial resolution in the image, yielding a 1-bit criterion half-pitch spatial resolution of 9.9 nm.}
    \label{fig:FGaT}
\end{figure}

Figure \ref{fig:FGaT}(a) shows the reconstructed amplitude contrast image of the FGaT flake. A clear magnetic contrast can be observed in the image, indicating that bending-magnet based soft X-ray ptychography can be applied also for magnetic imaging, with sub-10 nm half-pitch spatial resolution demonstrated by the FSC calculation (Fig. \ref{fig:FGaT}(b)). Note that, for the reconstruction of this image, a different initial probe guess for the elliptically polarized light had to be utilized. The use of a different probe guess is necessary to account for the change in the illumination of the FZP upon tilting the electron beam inside the PolLux bending magnet. 

In conclusion, we have shown that soft X-ray ptychographic imaging at a bending magnet beamline of a 4\textsuperscript{th} generation lightsource is not only possible, but also achieving single-digit nanometer resolutions at 700 eV with reasonable imaging statistics. Three sample systems were investigated. The first was a Siemens star resolution target to provide a direct comparison between this implementation of the technique and that at other instruments. For this sample system, a half-pitch spatial resolution better than 5 nm was demonstrated, which is at the current state-of-the-art for imaging at 700 eV. The other two sample systems, an ensemble of different diameter Fe NPs and a perpendicularly magnetized flake of FGaT, were selected as representatives for scientifically relevant sample systems and for dichroic imaging. Ptychographic imaging with 7.1 nm and 9.9 nm half-pitch spatial resolution respectively could be achieved within reasonable imaging times, demonstrating that the implementation reported here goes beyond a simple proof-of-concept experiment. 

These results underline the importance of endstation designs aimed at stable and highly precise sample positioning, of the new low-noise high-dynamic range 2D counting detectors for soft X-ray energies, and to the impact of 4\textsuperscript{th} generation synchrotron lightsources on CDI. Thanks to the brilliance and coherence offered by these new sources, bending magnet beamlines can successfully respond to the ever increasing demand for single-digit nanometer spatial resolution imaging from the scientific community. Outlooks for the technique include accessing micrometer thick magnets by leveraging the phase XMCD contrast \cite{Neethirajan2024} and the extension to three-dimensional imaging through the use of soft X-ray laminography \cite{Witte2020}. Time-resolved imaging beyond multiples of the synchrotron master clock frequency \cite{Butcher2025} will also be a possibility, especially as the upcoming generation of 2D X-ray detectors, e.g., Matterhorn \cite{Mezza2023}, or TimePix4 \cite{Llopart2022}, becomes available.

\section{Acknowledgments}

This work was performed at the PolLux (X07DA) beamline of the Swiss Light Source. The PolLux end station was financed by the German Ministerium f\"ur Bildung und Forschung (BMBF) through ErUM-Pro contracts 05K16WED, 05K19WE2 and 05K22WE2. SF acknowledges funding from the Forschungsfonds Aargau (FFAG) under grant agreement No. 20250930\_14\_PINPOINT. SS and AK acknowledge funding through the Swiss National Science Foundation (SNF) under Grant No. 10001192. JZ acknowledges funding through the SNF under Grant No. 10009241.

We gratefully acknowledge the pioneering lithography work, which paved the way to fabrication of the 5 nm Siemens star, by Jeroen Bosgra who sadly passed away too early. We finally thank Simon Wagner from MBI Berlin and Kai Litzius, Johannes Resl, Lilian Prodan, Felix B\"uttner, and Istvan Kezsmarki from the University of Augsburg for fabricating and providing the FGaT sample.

\bibliography{bibliography}

\end{document}